\documentclass[twocolumn]{aastex7}
\usepackage{amsmath}

\begin{document}

\title{North+Lone Star Supernova Host Survey II: Local Host-Galaxy Metallicity and the Hubble Residuals of Type Ia Supernovae}
\author[0009-0006-9538-4781]{Ann M. Isaacs} 
\email{isaac413@umn.edu}
\affiliation{School of Physics and Astronomy, University of Minnesota, 116 Church Street SE, Minneapolis, MN 55455, US}
\author[0000-0003-3142-997X]{Patrick Kelly}
\email{none}
\affiliation{School of Physics and Astronomy, University of Minnesota, 116 Church Street SE, Minneapolis, MN 55455, US}
\author[0000-0003-1349-6538]{J. Craig Wheeler} 
\email{none}
\affiliation{Department of Astronomy, University of Texas at Austin, Austin, TX, USA}
\author[0000-0003-1060-0723]{Wenlei Chen}
\email{none}
\affiliation{School of Physics and Astronomy, University of Minnesota, 116 Church Street SE, Minneapolis, MN 55455, US}

\date{\today}

\begin{abstract}

We present optical spectroscopy of 118 galaxies ($0.0026<z<0.058$) that have hosted Type Ia supernovae (SNe Ia), including 24 with Cepheid distance measurements, acquired using the George and Cynthia Mitchell Spectrograph on the Harlan J. Smith Telescope at McDonald Observatory. We measure the gas-phase oxygen abundances within a projected radius of 5 kiloparsecs from the position of each supernova. We calculate the Hubble residuals (HRs) ($\mu_{\rm SN}-\mu_z$) using the distances in the Pantheon+ sample. We find a step in HRs with oxygen abundance of -0.137 $\pm$ 0.038\,mag with 3.8$\sigma$ significance, where SNe Ia in oxygen-rich environments are more luminous after light-curve corrections. We also measure the step using the integrated spectrum of the galaxy and find a step of -0.0804 $\pm$ 0.043\,mag with 1.9$\sigma$ significance. We find that the step with local oxygen abundance is larger and more significant than the step with global abundance. We conclude that SN luminosities exhibit a strong dependence on local oxygen abundance that persists even after correction for both light-curve properties and the mass step.
\end{abstract}

\section{Introduction}
\label{sec:intro}

Type Ia supernovae (SNe Ia) have been used for more than two decades to measure the expansion history of the universe \citep[e.g.,][]{riess1998, perlmutter1998}. They are useful as standardizable candles because their peak luminosities can be estimated precisely using well-characterized correlations between stretch, color, and peak luminosity \citep[e.g.,][]{tripp1998, phillips1993, riess1996}. Their luminosities after correction can then be used to measure individual distances with $\sim8\%$ precision \citep[e.g.,][]{riess2022}. As a result, after calibration using Cepheid variable stars, they are one of the primary means to measure the Hubble constant, $H_0$. The measurement of $H_0$ from the Supernova $H_0$ for the Equation of State (SH0ES) team using SNe Ia, 73.04 $\pm$ 1.04 km s$^{-1}$ Mpc$^{-1}$\citep{riess2022}, is in greater than 5$\sigma$ tension with the measurement using the Cosmic Microwave Background performed by the Planck collaboration, $67.4\pm 0.5$ km s$^{-1}$ Mpc$^{-1}$ \citep{planck2018}. The source of this tension is not yet clear, with possibilities that range from systematic measurement error to new physics. 

Cepheid variable stars are massive, and therefore are found in star-forming galaxies. Consequently, samples of Cepheid calibrator and Hubble-flow SNe Ia with comparable host-galaxy properties are needed to mitigate any calibration bias associated with host-galaxy age.
We have known about a correlation between calibrated luminosities and host galaxy stellar mass for more than a decade \citep{kelly2010, sullivan2010, lampeitl2010, smith2020, kelsey2021}. Its discovery begged the question of its explanation, as comparatively massive galaxies are also, on average, older, metal enriched, and may have dust with distinct properties. Therefore, additional host properties, including the star formation rate (SFR) as derived from emission lines \citep{rigault2020, dixon2022}, dust \citep{brout2021, wiseman2022}, and metallicity \citep{campbell2016, galbany2022} have been examined to determine which may yield the strongest correlation. In the first paper in this series \citep{isaacs2025}, we constrained the correlation between corrected luminosities and H$\alpha$ surface brightness. We found that galaxy environments with high H$\alpha$ surface brightness hosted more luminous SNe Ia after light-curve correction, with a step in the Hubble residuals of -0.097 $\pm$ 0.051. This result is in 2.4$\sigma$ tension with the results from \citet{rigault2020}. The tension may come from a difference in survey design, as \citet{rigault2020} uses SNe from the Nearby Supernova Factory, an untargeted survey, while our work uses SNe from targeted surveys.

Here we focus on gas-phase oxygen abundance and constrain the correlation between metallicity and Hubble residuals (HRs). We define the Hubble residual as the difference $\mu_\mathrm{SN}-\mu_z$, where $\mu_{SN}$ is the distance modulus as inferred from the SNe Ia light curve and $\mu_z$ is the distance modulus predicted by the cosmological model and the redshift of the galaxy.

Independent samples have yielded constraints on a metallicity step using measurements of gas-phase metallicity of the entire host galaxy \citep[e.g., ][]{pan2014, campbell2016, morenoraya2018, galbany2022}. Most groups have found evidence for a metallicity step, and their results are in agreement that, after Tripp corrections, SNe Ia in metal-rich environments are more luminous, on average, than those in metal-poor environments. \citet{galbany2022} finds a step of -0.051 $\pm$ 0.026 at 1.96$\sigma$ significance with a sample size of 475 or -0.033 $\pm$ 0.022 at 1.49$\sigma$ significance with a sample size of 589, depending on correction method; \citet{childress2013a} finds a step of -0.103 $\pm$ 0.036 at 2.9$\sigma$ significance with a sample size of 69; \citet{pan2014} finds a step of -0.115 $\pm$ 0.046 at 2.5$\sigma$ significance with a sample size of 36. For comparison, the step with stellar mass was discovered with a size of 0.11-0.14\,mag at 2.2-2.8$\sigma$ \citep{kelly2010} and was recently found in the Sloan Digital Sky Survey-II Supernova Survey sample by \citet{ginolin2025a} with a size of 0.145 $\pm$ 0.021 at a significance of 6.8$\sigma$. On the other hand, some groups do not recover a metallicity step, such as \citet{dixon2022}, who fit a line and find a slope of -0.044 $\pm$ 0.033 at only 1.3$\sigma$ significance with a sample size of 625. 

Many efforts have found evidence for steps with several properties in the same sample \citep{sullivan2010, childress2013a, dixon2022, galbany2022}, sometimes with the step in another property such as SFR \citep{sullivan2010, galbany2022} or stellar mass \citep{childress2013a, dixon2022} at equal or higher significance than the step in metallicity. 
However, strong correlations between the age, metallicity, mass, and dust complicate interpretation \citep[e.g.,][]{tremonti2004, gallazzi2005}. 

Dust may also be a confounding factor affecting SNe Ia standardization. Light curve fitters attempt to account for the fact that dust attenuation can change the color of the SN. Traditionally, this is done by assuming a standard dust law that is identical across all SNe. \citet{brout2021} and \citet{meldorf2023} suggest that an $R_V$ that varies with environment can entirely account for the observed trend in HRs with respect to mass. However, \citet{duarte2023} find that a step with stellar mass correlation remains after correcting for dust. One way to address this uncertainty is to take observations of SNe Ia at near infrared (NIR) wavelengths, where dust attenuation is smaller. Using this method, \citet{uddin2020} and \citet{ponder2021} find that the mass step persists when using NIR measurements of the SN. However, \citet{johansson2021} do not find a correlation between HRs and host mass in NIR. \citet{wiseman2023} proposes that dust may play some role, but that intrinsic variation cannot be ruled out, and that more than one factor may be relevant when standardizing SNe Ia. 

The most commonly used parameterization of the relationship between the HRs of SNe Ia and their host galaxies is a simple step function. We will use this function in this work as several analyses \citep[e.g., ][]{sullivan2010, childress2013a, johansson2013, rose2019} have found that the correlation between SNe Ia HRs and host galaxy properties may be better represented by a step function than a linear correlation.

We measure gas-phase oxygen abundance in a 5 kpc radius around 118 SNe Ia and compare with the HRs from the Pantheon+ sample. We use a sample of SNe Ia host galaxies selected for their star-forming morphology, similar to the criteria used by \citet{riess2022}. We use SNe Ia whose light curves were acquired by the Harvard-Smithsonian Center for Astrophysics (CfA), the Carnegie Supernova Project (CSP), and the Lick Observatory Supernova Survey (LOSS). These three surveys primarily followed up SNe discovered by targeted SN searches. While previous papers have discussed local photometric color measurements \citep{jones2018, kelsey2021}, to the best of our knowledge this is the first paper to add spectroscopic measurements of specifically oxygen abundance in the local environments of SNe Ia. 

The paper is organized as follows. Data collection and analysis methods are covered in section \ref{sec:data}. Diagnostics of metallicity and statistical analysis are discussed in section \ref{sec:analysis}. Results are presented in section \ref{sec:results}. Section \ref{sec:discussion} contains our discussion, and section \ref{sec:conclusions} presents our conclusions.

\section{Data Collection and Processing}
\label{sec:data}

We have gathered integral field spectroscopy of host galaxy targets over 68 nights from April 21, 2012 through March 11, 2024 using the George and Cynthia Mitchell Spectrograph (GCMS; \citet{VIRUSP}) mounted on the 2.7-m Harlan J. Smith telescope at McDonald Observatory. GCMS is an integral field unit (IFU) with a field of view of 1.7$' \times $1.7$'$ field of view and 246 fibers with a diameter of 4.16$"$. We used a three-dither pattern, which covers 99\% of the field \citep{VENGA1}, and took two exposures at each dither. We selected the host galaxies by visual inspection to include only galaxies with star-forming morphologies, both to allow for measurements of gas-phase metallicity and to match the criteria used in the SH0ES analysis \citep{riess2022}. We also included 13 early-type galaxies to address selection bias effects as discussed in our previous paper, \citet{isaacs2025}. We performed image processing using {\tt Vaccine} \citep{vaccine} and routines developed by the VIRUS-P Exploration of Nearby GAlaxies (VENGA) project \citep{VENGA1, VENGA2}. We made use of broadband images from Pan-STARRS 1 \citep{PS1-1, PS1-5, PS1-6, https://doi.org/10.17909/s0zg-jx37}, the Sloan Digital Sky Survey \citep{SDSS1, SDSS2, SDSS_photo}, and the Zwicky Transient Facility \citep{ZTF} to perform absolute flux calibration and astrometry fitting. We then extracted flux in a circular aperture with a radius of 5 kpc, calculated using the redshift of the galaxy for Hubble flow galaxies and the SH0ES Cepheid distance \citep{riess2022} for Cepheid hosts, around the location of the SN and fit the spectrum using the penalized PiXel Fitting method (\texttt{pPXF}) \citep{pPXF-1, pPXF-2, pPXF-3}. For further details of this process, refer to the previous paper in this series, \citet{isaacs2025}. 

\begin{figure}
    \centering
    \includegraphics[width=0.48\textwidth]{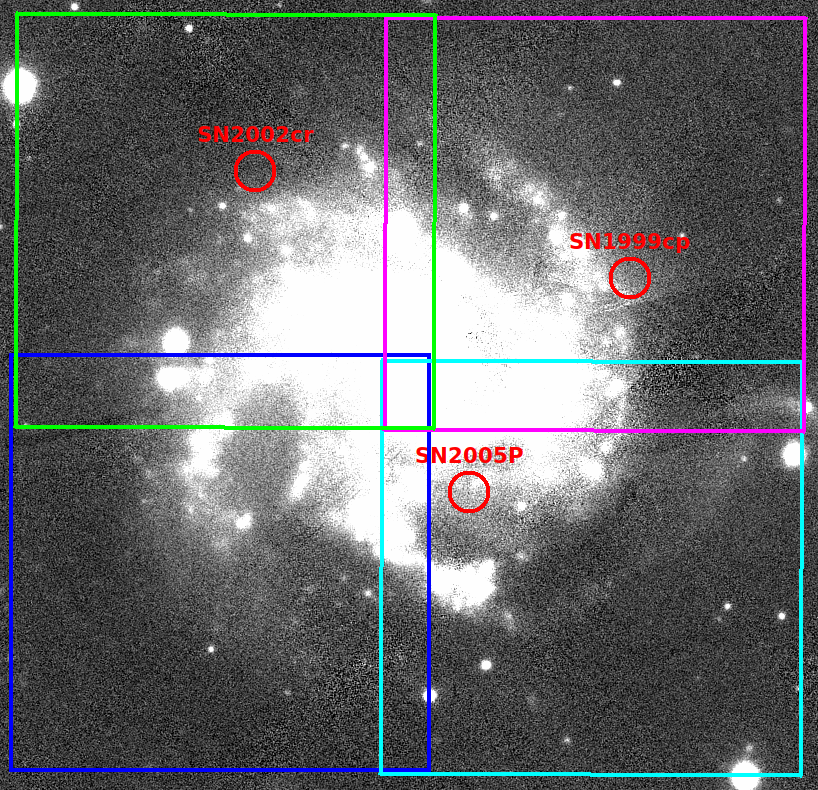}
    \caption{NGC5468, an example of a galaxy which required multiple pointings to cover the entire galaxy. In this case the galaxy required four pointings. Each box represents the area covered by one pointing.}
    \label{fig:pointings}
\end{figure}

This dataset also adds 24 Cepheid host galaxies to the sample of 94 galaxies in the previous paper in this series \citep{isaacs2025}, for 27 additional measurements of SN Ia environments. Due to the larger angular sizes of these galaxies, some were covered with multiple pointings, as shown in Fig. \ref{fig:pointings} for NGC\,5468, which hosted SN1999cp, SN2002cr, and SN2005P. The coordinates of the fields were decided using a Pan-STARRS 1 \textit{r}-band reference image of the galaxy. These galaxies did not have background fibers in the original image, requiring separate background frames to be taken. For galaxies with only one pointing, the total exposure time was 450 seconds. For galaxies with multiple pointings, we divided the 450 second exposure time evenly among the different pointings, so, for example, a host galaxy requiring two pointings would be observed for 225 seconds at each pointing. The background frames were observed for half the time of the original exposure and later normalized with respect to exposure time. 

Some host galaxies contained a single exposure at one of the three dithers with a contaminant, such as a satellite. In this case, we eliminated that frame and duplicated the other frame at the same dither position in order to have equal coverage at all dithers. These are the hosts NGC\,5468, containing SN\,1999cp and SN\,2002cr, and SN\,2005P; and NGC\,5861, containing SN\,2017erp. Our sample also contains Cepheid hosts which have hosted more than one SNe Ia. These are NGC\,3147 (SN\,1997bq and SN\,2021hpr) and NGC\,5468 (SN\,1999cp, SN\,2002cr, and SN\,2005P). 

\subsection{Hubble Residuals}

In this paper we use two versions of the HRs for our galaxies: one set with mass step correction applied, and one where no mass step correction have been applied. For galaxies that do not host Cepheids, we used the redshift provided in the Pantheon+ sample to calculate $\mu_z$ assuming flat $\Lambda$CDM cosmology with $\Omega_M=0.298$ \citep{scolnic2018} and Hubble constant of $H_0=73.04$ km s$^{-1}$ Mpc$^{-1}$ \citep{riess2022} with the astropy cosmology package \citep{astropy2013, astropy2018, astropy2022}. We also include an additional uncertainty in redshift representing a peculiar velocity of 350 km s$^{-1}$ \citep{hicken2009}. In the case of the Cepheid hosts, for the model distance represented by $\mu_z$ for Hubble flow galaxies, we instead used the distance moduli computed from Cepheid observations estimated by \citet{riess2022}. 

A selection of the data used in this paper is provided in Table \ref{tab:dataprev}. The complete data can be found online. 

\subsubsection{No Mass Step Correction}

The set of HRs where no mass step correction has been applied was derived from distances provided to us by the Pantheon+ team (D. Brout, personal communication), and is distinct from the HRs published in \citep{brout2022}. In this version, the stellar mass dependence is modeled as a step function of $\gamma=0.05425$ at $\log_{10}(M_{\odot})=10$, and the authors remove this best-fitting step from the distances. For our analysis, we reverse the correction for the mass step by subtracting $\gamma/2$ from the distance moduli of SNe in high-mass galaxies and adding $\gamma/2$ to the distance moduli of SNe in low-mass galaxies. We will refer to this set of HRs as the set with no mass-step correction.

\subsubsection{With Mass Step Correction}

The set of HRs with mass step correction applied is the published Pantheon+ sample \citep{brout2022}. In this version, the authors model a mass step that also has a color dependence, and they remove the best-fit model from the published HRs. We made no changes to these distance modulus measurements. We calculated the uncertainty in the light curve based distance modulus using the raw uncertainty on $m_B$ and the uncertainty on $M_B$, as the provided uncertainty on the distance modulus is the diagonal of the covariance matrix and not appropriate to use for fitting. We will refer to this set of HRs as the set with mass-step correction. By comparing this sets of HRs to the set without mass step correction, we are able to assess the extent to which any step in oxygen abundance is already corrected for by the mass step.

We also note an offset of the light curve based distance moduli, $\mu_{SN}$ in the data provided by the Pantheon+ team and the published Pantheon+ data, where the $\mu_{SN}$ in the published data are about 0.1 magnitude greater. Therefore, we subtract the median of the HRs in the sample with mass step correction, 0.114 mag, from the HRs. While this ensures the two datasets are fully comparable, it does not affect our final results, as the same offset is applied to every data point.

\section{Analysis}
\label{sec:analysis}

As described in detail in \citet{isaacs2025}, we extracted the spectrum in a 5\,kpc radius around the SN, where the aperture was calculated using the angular diameter distance to the galaxy. Using the luminosity distance, we converted from surface brightness to luminosity. 

We next extracted an integrated spectrum of the entire galaxy in order to estimate its ``global'' oxygen abundance. We determined which pixels would be included in the global aperture by using the IFU datacube to create a synthesized broadband image in the \textit{r} band and computing a segmentation map with \texttt{photutils}. In cases of superimposed stars or companion galaxies, we used the deblend function in \texttt{photutils} to separate out these extraneous sources and identify the only pixels associated with the host galaxy \citep{photutils}. 

\begin{figure}[htbp]
    \centering
    \includegraphics[width=0.47\textwidth]{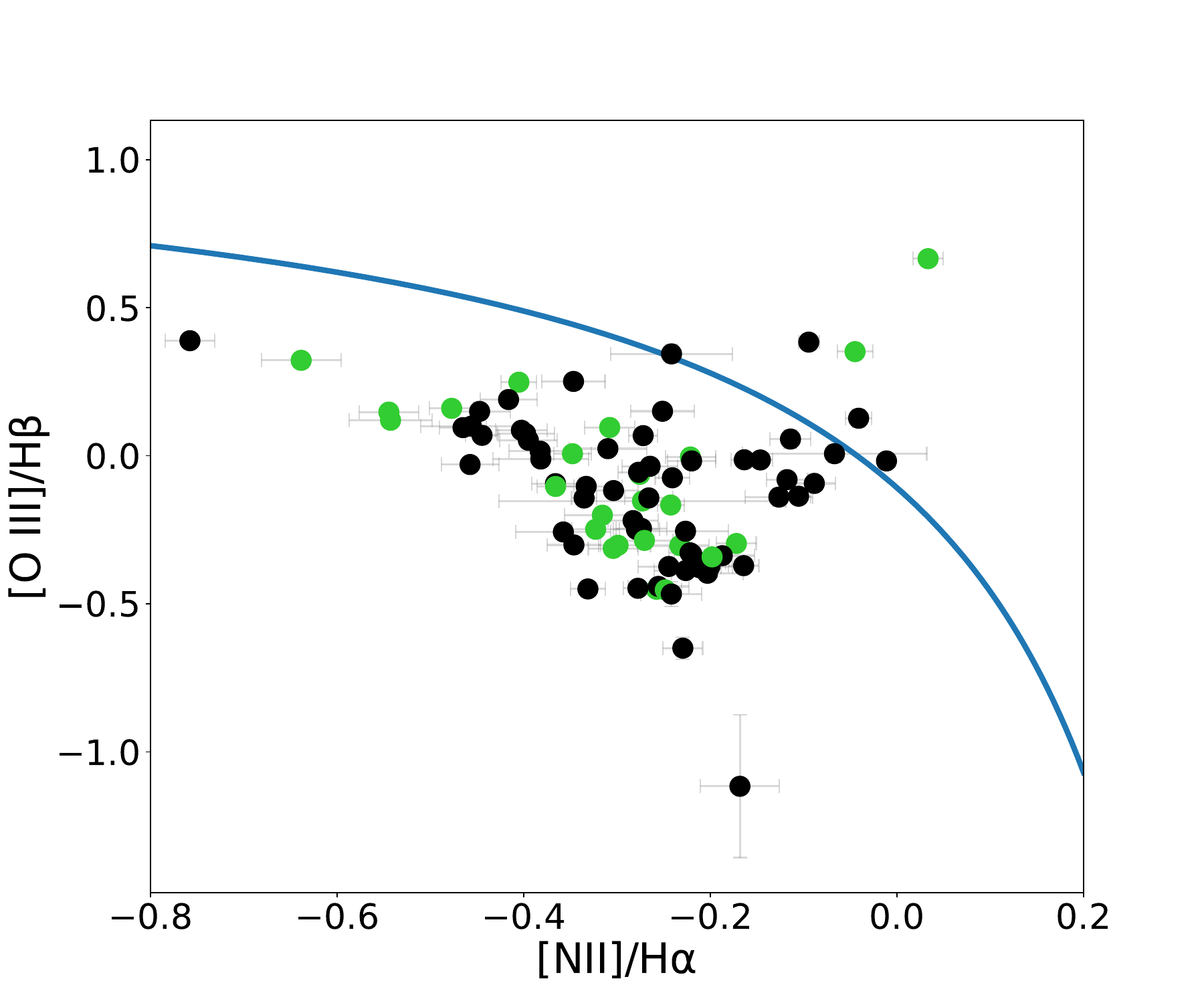}
    \caption{BPT diagram of regions surrounding the SN locations with boundaries. Cepheid calibrators are shown in green, and cosmological galaxies in black. The blue line shows the cutoff between star-forming regions and AGN given by \citet{kewley2001} used in this work.}
    \label{fig:BPT}
\end{figure}

Because we wished to infer gas-phase oxygen abundance using diagnostics calibrated with photoionization models for HII regions, we wanted to identify HII regions ionized by massive stars. We therefore placed the spectra we extracted around the SN site on a Baldwin-Phillips-Terlevich (BPT) plot \citep{bpt1981}. We found that the majority of the regions around our SNe are star-forming, with very few extraction regions that are classified AGN, as shown in Fig. \ref{fig:BPT}. We chose to use the cutoff line proposed in \citet{kewley2001}, also shown in Fig. \ref{fig:BPT}, to exclude AGN, which account for only a handful of regions. 

We also adopted a minimum signal-to-noise ratio (SNR) for the emission lines we use to infer oxygen abundance. For the N2 measure, [N II]/H$\alpha$ \citep{alloin1979, pettinipagel2004}, discussed further in Section \ref{sec:metalmeasure}, we require the SNR of the H$\alpha$ line to be greater than 10. For O3N2, which is also discussed in detail in Section \ref{sec:metalmeasure}, we require the SNR of the H$\alpha$, H$\beta$, [N II], and [O III] lines to be greater than 2. This minimum SNR matches the criteria used by \citet{galbany2022}. 

We study only SNe after applying cuts for SNe used by the SH0ES team \citep{riess2022}. The SH0ES analysis uses only SNe with color $|c|<0.15$ and stretch $|x_1|<2$ \citep{riess2022}, and we apply these same cuts to our sample for that analysis. This analysis will therefore use only the SNe Ia that pass these cuts and will be used in cosmological measurements.

We compare the mean of the HRs of galaxies with oxygen abundances above a certain cutoff value with the mean of the HRs of galaxies with abundances below that cutoff. In this analysis, we use the median of the abundances we measure in our sample as our cutoff point. 

We use the maximum likelihood method as described by \citet{jones2018} and \citet{rigault2020}, and used by \citet{isaacs2025}. In this model, distinct Gaussian functions describe the respective probability distributions for the HRs of the SNe on each side of the step. We calculate the probability of a given SN Ia being on either side of the step using the posterior probability distribution of the metallicity of the host-galaxy region. We next used Markov Chain Monte Carlo fitting to make inferences about the mean and standard deviation on each side of the step. To calculate the value of the step, we subtract the mean of the HRs of SNe Ia in host galaxies with low metallicity from the mean of the HRs of SNe Ia in host galaxies with high metallicity. For full details of the log likelihood function and fitting methods, refer to \citet{isaacs2025}.

\subsection{Metallicity Diagnostics}
\label{sec:metalmeasure}

For this analysis, we use two diagnostics: N2 and O3N2. N2 is a simple ratio of [N II] to H$\alpha$ emission, given in the following equation:

\begin{equation}
    \text{N2}=\frac{\text{[N II]}\lambda6583}{\text{H}\alpha}
\end{equation}

We estimate 12+log(O/H) using Equation 1 from \citet{pettinipagel2004}, 
\begin{equation}
    12+\log(\text{O/H})=8.90+0.57\times\text{N2}
\end{equation}

O3N2 was a diagnostic proposed first by \citet{alloin1979}, and \citet{pettinipagel2004} derived a widely used calibration. O3N2 is defined as

\begin{equation}
    \text{O3N2}=\log_{10}\left(\frac{\text{[O III]}\lambda5007/\text{H}\beta}{\text{[N II]}\lambda6583/\text{H}\alpha}\right).
    \label{eq:o3n2}
\end{equation}

We then estimate 12+log(O/H) using Equation 3 from \citet{pettinipagel2004}, 
\begin{equation}
    12+\log(\text{O/H})=8.73-0.32\times \text{O3N2}. 
\end{equation}

\noindent\citet{pettinipagel2004} found that O3N2 yields an accurate estimate of oxygen abundance over the range $-1 < \text{O3N2} < 1.9$, and has greater sensitivity than N2 does at abundances above solar metallicity. The host galaxy extraction regions in this sample have values of the O3N2 diagnostic in the range $-0.94 < \text{O3N2} < 1.31$; therefore, all our host galaxies are in the range in which O3N2 is well calibrated and a sensitive diagnostic. It is also used by other researchers studying host galaxy metallicity such as \citet{campbell2016} and \citet{galbany2022}, allowing for direct comparisons. Both indicators only incorporate ratios of emission-line fluxes that are adjacent in wavelength, which provides relative insensitivity to dust. 

We use both diagnostics because they have different strengths. O3N2 is a more precise indicator than N2 at high abundances, yielding 12+log(O/H) to within 0.25 dex \citep{pettinipagel2004}, but makes use of measurements of four strong emission lines. N2, on the other hand, saturates at metallicities above solar \citep{bpt1981}, and in general has a precision of only 0.4 dex \citep{pettinipagel2004}, but only uses two lines. 

\section{Results}
\label{sec:results}

\begin{figure}[h!tbp]
    \centering
    \includegraphics[width=0.45\textwidth]{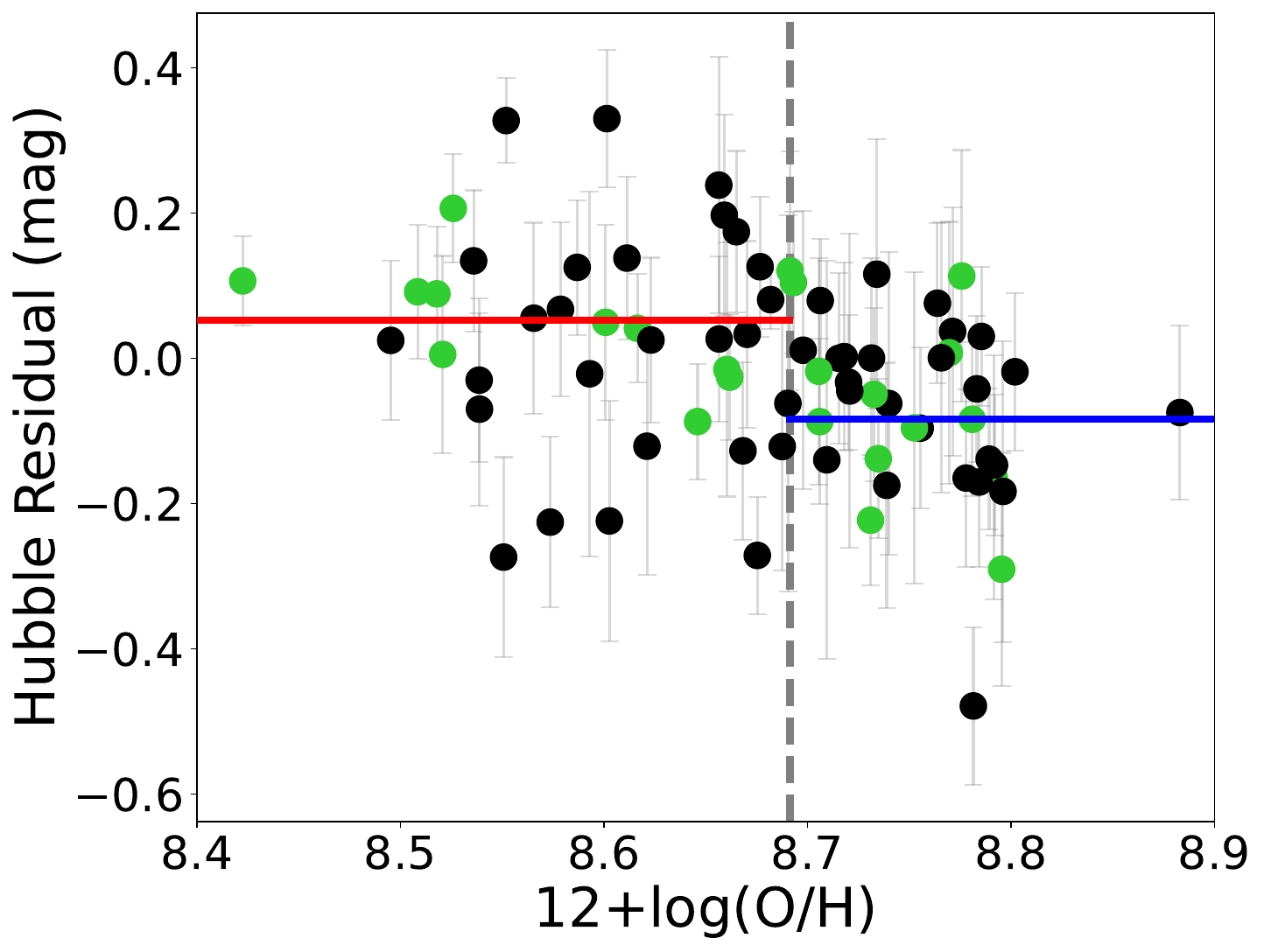}
    \caption{Plot of 12+log(O/H) derived from O3N2 versus HRs. Black points represent Hubble flow galaxies. Green points represent Cepheid hosts. The gray dashed vertical line represents the median and split point. The solid red line shows the median of HRs for galaxies with metallicities below the split point, and the solid blue line shows the median of HRs for galaxies with metallicities above the split point. These plots use HRs with no mass step correction applied.}
    \label{fig:logOH}
\end{figure}

The main sample is constructed using light curve cuts applied in cosmological measurements based on their color and stretch values, as discussed in section \ref{sec:analysis}, and uses the HRs with no mass step correction. When we consider O3N2 in this main sample, we find a step of -0.136 $\pm$ 0.0378 at 3.6$\sigma$ significance when the step location is at the median of the sample, 12+log(O/H)=8.71, as shown in Table \ref{tab:logOH} and shown in Figure \ref{fig:logOH}. Overall, our results show that SNe Ia in host environments with low metallicity on average have more positive Hubble residuals, meaning that SNe Ia in low-metallicity environments tend to be dimmer than their counterparts in high-metallicity environments after light-curve correction. 

\subsection{No Mass Step Correction}

When using HRs with no mass step correction, we find a step with global measurements of oxygen abundance of -0.0794 $\pm$ 0.0439 at 1.8$\sigma$ significance. We find that the step is smaller and less significant when using the integrated spectrum of the host galaxy compared to the spectrum within 5\,kpc of the explosion site, as shown in Table \ref{tab:logOH}. 

\begin{table*}[h!tbp]
    \centering
    \begin{tabular}{|c|c|c|c|c|}
        \hline
        Step Location & Region & Sample Size & Step Size (mag) & Significance \\
        \hline
        8.71 & Local  & 75 & -0.136 $\pm$ 0.0378 & 3.6$\sigma$ \\
        8.71 & Global & 75 & -0.0794 $\pm$ 0.0439 & 1.8$\sigma$ \\
        \hline
    \end{tabular}
    \caption{Step location, sample size, step size, and significance in 12+log(O/H) as derived from O3N2 for local and global measurements of oxygen abundances. ``Local" refers to the oxygen abundance measured with a 5 kpc radius of the location of the supernova; ``global" refers to oxygen abundance measured from the integrated spectrum of the galaxy. The HRs used for this table have no mass step correction applied.}
    \label{tab:logOH}
\end{table*} 

\begin{figure}[h!tbp]
    \centering
    \includegraphics[width=0.45\textwidth]{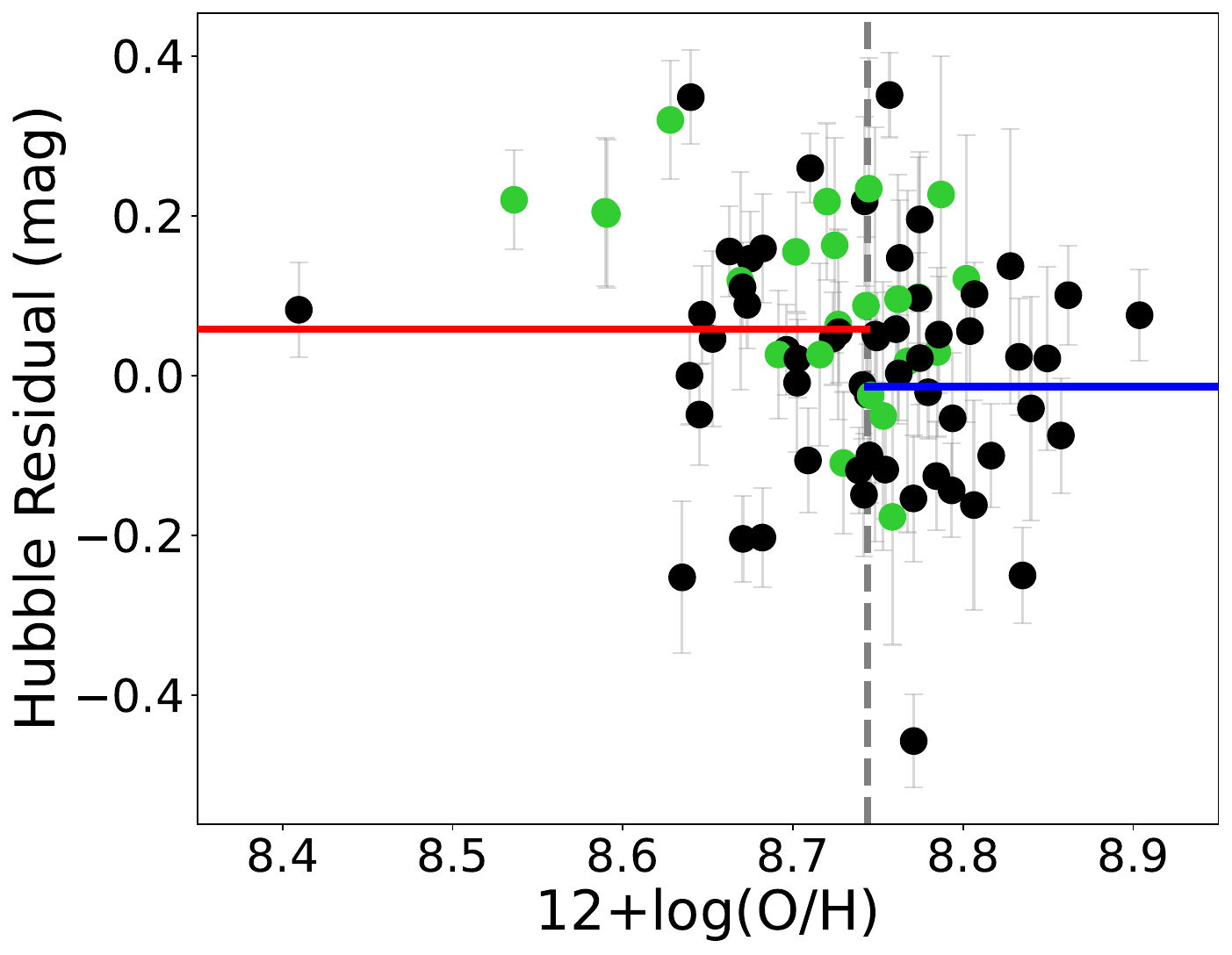}
    \caption{Plot of 12+log(O/H) derived from N2 versus HRs. Black points represent Hubble flow galaxies. Green points represent Cepheid hosts. The gray dashed vertical line represents the median and split point. The solid red line shows the median of HRs for galaxies with metallicities below the split point, and the solid blue line shows the median of HRs for galaxies with metallicities above the split point. These plots use HRs with no mass step correction applied.}
    \label{fig:N2}
\end{figure}

With respect to N2, we find in general that there are steps in oxygen abundance, but below 2$\sigma$ significance, as shown in Table \ref{tab:N2} and Figure \ref{fig:N2}. The result with our main sample, where light curve cuts have been applied and Cepheid hosts are included, is a step of -0.0705 $\pm$ 0.0417 at 1.7$\sigma$ significance. For the global measurement of oxygen abundance, the step size for the main sample is $-0.0907 \pm 0.0409$ at 2.2$\sigma$. We find that the global step in N2 is larger and more significant than when using local measurements, the opposite of the trend we observed when using O3N2. 

\begin{table*}[h!tbp]
    \centering
    \begin{tabular}{|c|c|c|c|c|}
        \hline
        Step Location & Region & Sample Size & Step Size (mag) & Significance \\
        \hline
        8.74 & Local  & 81  & -0.0705 $\pm$ 0.0417 & 1.7$\sigma$ \\
        8.74 & Global & 81  & -0.0907 $\pm$ 0.0409 & 2.2$\sigma$ \\
        \hline
    \end{tabular}
    \caption{As Table \ref{tab:logOH}, but using N2 instead of O3N2 to measure oxygen abundance, giving step location, sample size, step size, and significance. ``Local" refers to the oxygen abundance measured with a 5 kpc radius of the location of the supernova; ``global" refers to oxygen abundance measured from the integrated spectrum of the galaxy. The HRs used for this table have no mass step correction applied.}
    \label{tab:N2}
\end{table*} 

As a point of comparison, we also calculate the step in N2 using the SNR cuts for O3N2 with HRs that have not been corrected for the mass step. These results are presented in Table \ref{tab:N2_extra}. The step is stronger than that presented in Table \ref{tab:N2}, but it remains under 3$\sigma$ significance. 

\begin{table*}[h!tbp]
    \centering
    \begin{tabular}{|c|c|c|c|c|}
        \hline
        Step Location & Region & Sample Size & Step Size (mag) & Significance \\
        \hline
        8.74 & Local & 75 & -0.0963 $\pm$ 0.0426 & 2.3$\sigma$ \\
        \hline
    \end{tabular}
    \caption{As Table \ref{tab:N2}, but using the SNR criteria for O3N2 instead of a simple H$\alpha$ cut as discussed in section \ref{sec:metalmeasure}, giving step location, sample size, step size, and significance. ``Local" refers to the oxygen abundance measured with a 5 kpc radius of the location of the supernova. The HRs used for this table have no mass step correction applied.}
    \label{tab:N2_extra}
\end{table*} 

\subsection{With Mass Step Correction}

\begin{figure}[h!tbp]
    \centering
    \includegraphics[width=0.45\textwidth]{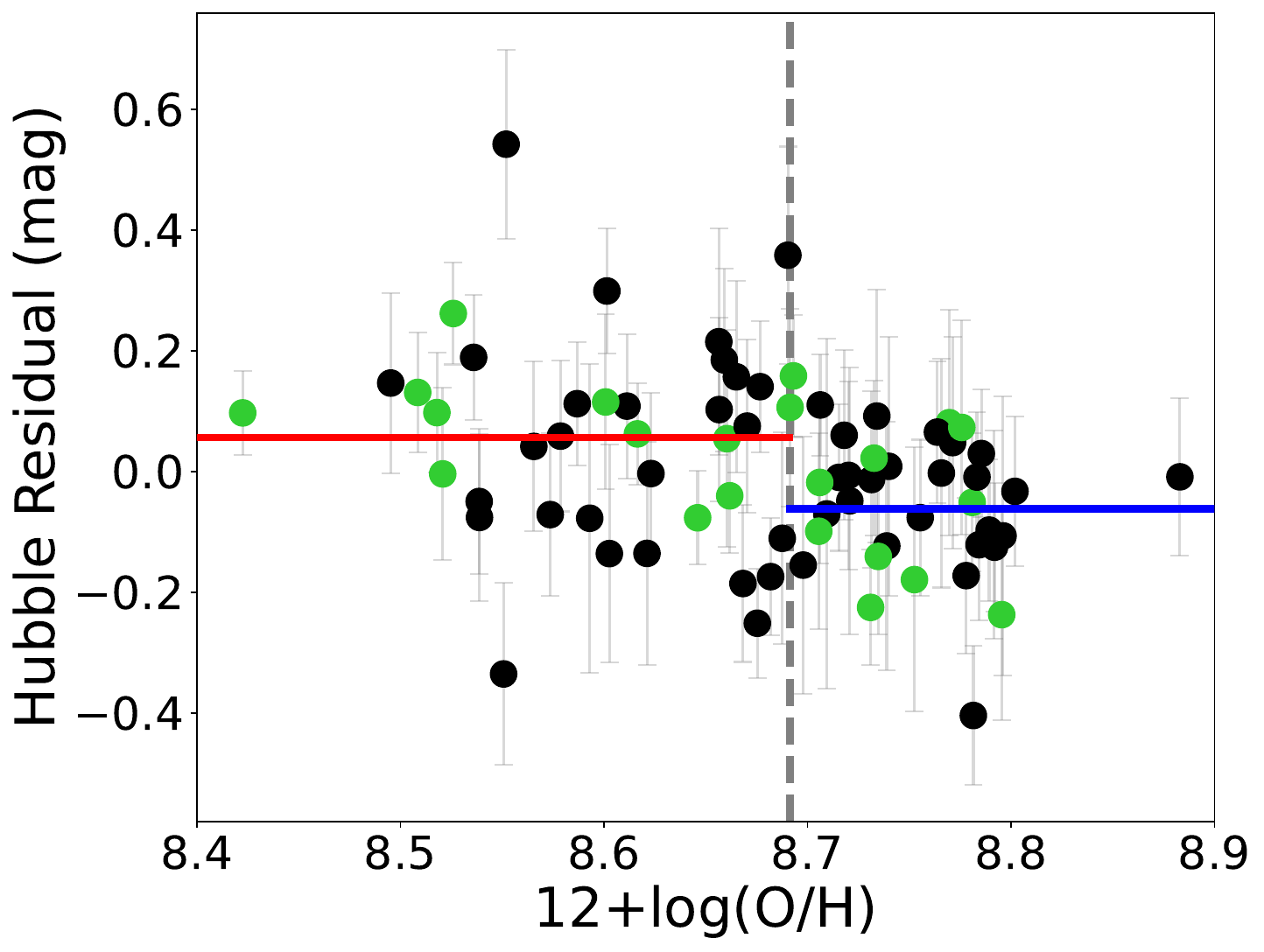}
    \caption{Plot of 12+log(O/H) derived from O3N2 versus HRs using the Pantheon+ residuals from \citet{brout2022}. Black points represent Hubble flow galaxies. Green points represent Cepheid hosts. The gray dashed vertical line represents the median and split point. The solid red line shows the median of HRs for galaxies with metallicities below the split point, and the solid blue line shows the median of HRs for galaxies with metallicities above the split point. These plots use HRs with mass step correction applied.}
    \label{fig:logOH_pan}
\end{figure}

We also perform an analysis using HRs that have been corrected for a color-dependent mass step as detailed in \citet{brout2022}. This analysis uses only local measurements of oxygen abundance. When using O3N2, we find that the step is smaller and less significant after applying mass step correction, as shown in Table \ref{tab:logOH_pan} and Figure \ref{fig:logOH_pan}, but still above 3$\sigma$ significance.

\begin{table*}[h!tbp]
    \centering
    \begin{tabular}{|c|c|c|c|c|}
        \hline
        Step Location & Region & Sample Size & Step Size (mag) & Significance \\
        \hline
        8.71 & Local  & 75 & -0.122  $\pm$ 0.0390 & 3.1$\sigma$ \\
        \hline
    \end{tabular}
    \caption{Step location, sample size, step size, and significance in 12+log(O/H) as derived from O3N2. ``Local" refers to the oxygen abundance measured with a 5 kpc radius of the location of the supernova. This result uses HRs with mass step correction applied.}
    \label{tab:logOH_pan}
\end{table*} 

When using N2 to measure oxygen abundance, unlike the O3N2 measurements, we find that the steps are larger and more significant when using HRs with mass step correction applied than those using HRs with no mass step correction, although the tensions are low. 

\begin{table*}[h!tbp]
    \centering
    \begin{tabular}{|c|c|c|c|c|}
        \hline
        Step Location & Region & Sample Size & Step Size (mag) & Significance \\
        \hline
        8.74 & Local  & 81  & -0.0907 $\pm$ 0.0420 & 2.2$\sigma$ \\
        \hline
    \end{tabular}
    \caption{As Table \ref{tab:logOH}, but using N2 instead of O3N2 to measure oxygen abundance, giving step location, sample size, step size, and significance. ``Local" refers to the oxygen abundance measured with a 5 kpc radius of the location of the supernova. This result uses HRs with mass step correction applied.}
    \label{tab:N2_pan}
\end{table*} 

\begin{figure}[h!tbp]
    \centering
    \includegraphics[width=0.45\textwidth]{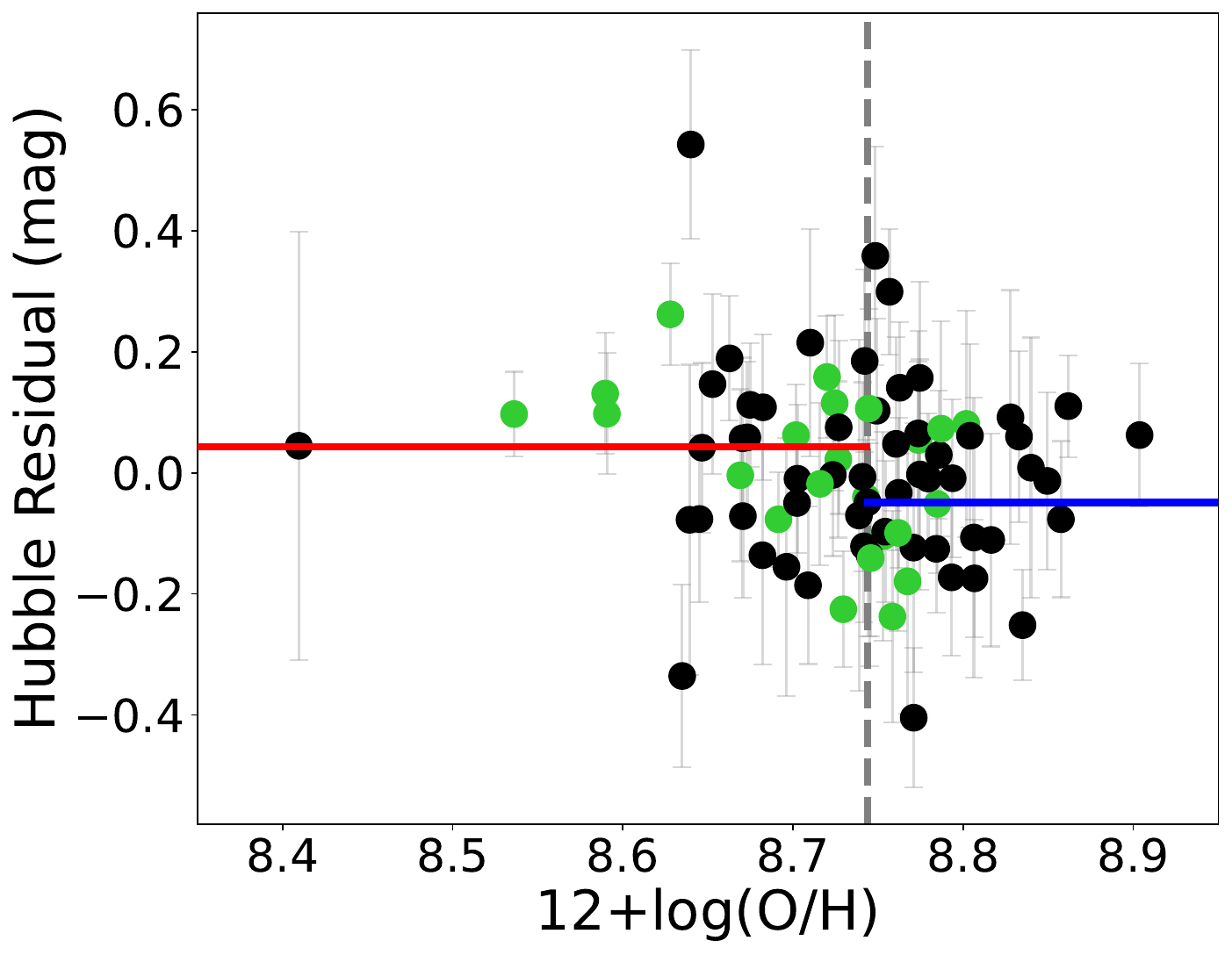}
    \caption{Plot of 12+log(O/H) derived from N2 versus HRs using the Pantheon+ residuals from \citet{brout2022}. Black points represent Hubble flow galaxies. Green points represent Cepheid hosts. The gray dashed vertical line represents the median and split point. The solid red line shows the median of HRs for galaxies with metallicities below the split point, and the solid blue line shows the median of HRs for galaxies with metallicities above the split point. These plots use HRs with mass step correction applied.}
    \label{fig:N2_pan}
\end{figure}

\subsection{Additional Analyses}

As a test of the importance of the extraction radius, we calculated the oxygen abundance step when using a 1 kpc radius instead of the 5 kpc used elsewhere. We found that the step including Cepheid hosts and after applying light curve cuts is -0.129 $\pm$ 0.0478, a tension of 0.3$\sigma$ with our main result of -0.136 $\pm$ 0.0378. We therefore conclude that the choice of extraction radius does not strongly influence our final results.

We performed an additional analysis in which we included SNe Ia that do not pass the light curve cuts due to having $|x_1|>2$ or $|c|>0.15$, the details of which can be found in Appendix \ref{app:LC}. The step including these non-cosmological SNe Ia is -0.153 $\pm$ 0.0378 at 4.0$\sigma$ significance. 

We also carried out an analysis that excluded Cepheid host galaxies. The results of this analysis can be found in Appendix \ref{app:ceph}. The step when excluding Cepheid hosts is -0.121 $\pm$ 0.0490 at 2.5$\sigma$.

\section{Discussion}
\label{sec:discussion}

We find that when using 12+log(O/H) estimated from O3N2 and applying light curve cuts, there is a step of -0.136 $\pm$ 0.0378 at 3.6$\sigma$ in the HRs with no mass step correction, where SNe in low-metallicity environments are dimmer than those in high-metallicity environments. Our finding agrees qualitatively with many published studies, which have found varying degrees of evidence that SNe in low-metallicity environments based on 12+log(O/H) are dimmer after light-curve correction \citep{dandrea2011, childress2013a, pan2014, galbany2022}. A more detailed comparison is presented in Appendix \ref{app:compare}. In general, we find that the oxygen abundance step we measure from local environments has a higher significance than the global steps found in other studies, and is to our knowledge the highest significance of any step in oxygen abundance. Our oxygen abundance step using global measurements meanwhile is in agreement with the global steps found in these other studies.

\subsection{Influence of Mass Step Correction}

We find that a step in HRs with oxygen abundance is present in the Pantheon+ dataset that has already been corrected for a mass step. In our main sample, the O3N2 step without mass-step correction is -0.136 $\pm$ 0.0378; with mass-step correction, the step is -0.122 $\pm$ 0.0390. For the N2 diagnostic, the step is stronger in the sample with mass-step correction. The N2 sample without mass-step correction is -0.0705 $\pm$ 0.0417; with mass-step correction, the step is -0.0907 $\pm$ 0.0420. We therefore find that applying mass step correction does not significantly impact our measurements of the local oxygen abundance step. The robust evidence for a step implies that local gas-phase oxygen abundance contains additional information that is useful when standardizing SNe Ia luminosities.

\subsection{Comparison of Metallicity Diagnostics}

When using the N2 diagnostic, we find that the step in HRs with local oxygen abundance does not exceed 2$\sigma$ significance, while the step measured using O3N2 exceeds 3$\sigma$ significance. A direct comparison between N2 and O3N2 in the main sample yields a tension of 1.2$\sigma$. While the statistical tension is low, the change from a step below 2$\sigma$ to one greater than 3$\sigma$ is intriguing to us. This may be related to the fact that we required detections of H$\beta$ and [O III] to construct the O3N2 sample.
Indeed, fourteen galaxies included in the N2 sample are not present in the O3N2 sample. To test the impact of this difference, we calculated the N2 step using the same sample of host-galaxy regions that make up the O3N2 sample. We find that the size and significances of the N2 step in Table \ref{tab:N2_extra}, which uses the O3N2 SNR criteria, is larger than the N2 step in the Table \ref{tab:N2}, which uses the N2 criteria. In our main sample, this change of SNR criteria reduces the tension between the N2 step and the O3N2 step to 0.70$\sigma$. However, the significance of the N2 step when using the O3N2 SNR criteria, 2.3$\sigma$, while greater than the significance of the N2 step using N2 SNR criteria, 1.7$\sigma$, is still below 3$\sigma$.

We therefore investigate the fourteen galaxies present in the sample using the N2 criteria that do not pass the O3N2 cuts. 
Six of these galaxies have an early-type morphology \citep{NED}. Consequently, the strong nebular lines may arise from ionization by AGN, or LINERs, and the [N II]/H$\alpha$ emission-line ratio may not representative of the true oxygen abundance. 

Another possible cause is the saturation of N2 at high oxygen abundances as discussed in section \ref{sec:metalmeasure}. N2 may behave differently because it cannot fully capture the properties of the high oxygen abundance galaxies. We suggest that this discrepancy between different metrics that should measure the same quantity is worthy of future study with other diagnostics of metallicity and oxygen abundance. 

\subsection{Comparison Between Global and Local Oxygen Abundances}

Here we have measured oxygen abundance in the local environment of the SNe as well as of the entire host galaxy. We do not find that the global oxygen abundance tends to be systematically higher or lower than the local one. The mean difference between the local oxygen abundance and the global one is -0.00885 $\pm$ 0.00788, 1.1$\sigma$ from zero. We find that when considering 12+log(O/H) derived from O3N2, the global step is smaller with less significance when using global measurements as opposed to local ones. In the main sample, the local step is -0.136 $\pm$ 0.0378 at 3.6$\sigma$, while the global step is -0.0794 $\pm$ 0.0439 at 1.8$\sigma$, a difference of 1$\sigma$.

However, when instead using the N2 diagnostic, we find that the global measurements do not strongly differ from the local ones. The local step is -0.0705 $\pm$ 0.0417 at 1.7$\sigma$, while the global step is -0.0907 $\pm$ 0.0409 at 2.2$\sigma$, a difference of only 0.4$\sigma$. We note that the global N2 step is larger and more significant than the global O3N2 step. However, it is not larger or more significant than the local O3N2 step. We feel that the fact that the step is stronger globally than locally when using O3N2, but that is not the case when using N2, is worthy of investigation with a larger, future sample.

\subsection{Theoretical Considerations}

\citet{timmes2003}, using 1-dimensional simulations of Chandrasekhar mass white dwarfs, found that white dwarf progenitors with higher metallicity produce less nickel-56 and are therefore less luminous. In practice, using the metallicity of the environment around the supernova as a tracer for the metallicity of the white dwarf, this would imply that SNe Ia in a high-metallicity environments should be less luminous and have higher HRs. This is the opposite of what we find in this paper, where the SNe Ia we observe in high-metallicity environments are more luminous with lower HRs. \citet{kasen2009}, using 2-dimensional models, found an additional relationship: white dwarf progenitors with higher metallicity also have more quickly evolving light curves. Combining the two theoretical results, \citet{kasen2009} then predict that the narrower light curves of high-metallicity progenitors cause overcorrection when applying Tripp corrections, meaning that after Tripp corrections, high-metallicity progenitors would appear more luminous. Our results, therefore, are in line with this prediction for SNe Ia after light curve corrections. 

\section{Conclusions}
\label{sec:conclusions}

In this paper, we have measured oxygen abundances both within a 5 kpc radius around the SN and of the entire host for 118 SNe Ia host galaxies, and compared those measurements to the HRs of the SNe Ia. We have added to the literature on local host environments, that previously used local photometric color \citep{jones2018, kelsey2021}, by taking spectroscopic measurements.

To the best of our knowledge, this is the first paper to constrain the dependence of HRs on the local ($r=5$ kpc) oxygen abundance. When using 12+log(O/H) derived from the O3N2 diagnostic, we find a step in the HRs of -0.136 $\pm$ 0.0378 at 3.6$\sigma$ when using local measurements and a split point of 12+log(O/H)=8.71, and a step of -0.0794 $\pm$ 0.0413 at 1.8$\sigma$ when using global measurements and the same split point. SNe Ia in comparatively high oxygen abundance environments are more luminous than those in low oxygen abundance environments, after light curve correction, both with and without mass step correction applied. 

We compare both the local and global steps we have measured with the constraints from other papers, which have all measured a global step. We find that our step using global measurements is in less than 1$\sigma$ tension with \citet{pan2014} and \citet{childress2013a} and 0.56-1.1$\sigma$ tension with \citet{galbany2022} depending on the correction method. Our step using local measurements is in 1$\sigma$ or less tension with \citet{pan2014} and \citet{childress2013a}, but 1.9-2.4$\sigma$ tension with the results from \citet{galbany2022} depending on the correction method (see Table \ref{tab:compare}). We also find that the significance of our local step, 3.6$\sigma$, is higher than any of the papers presented here, and to our knowledge is the most significant step with respect to oxygen abundance yet reported. 

We find that the global step in 12+log(O/H) is smaller and less significant than the local step (see Table \ref{tab:logOH}). We also find that the oxygen abundance step persists after correction for a step in HRs with respect to host-galaxy stellar mass as performed by the Pantheon+ team \citet{riess2022}, with the step before mass step correction using local measurements being -0.136 $\pm$ 0.0378 at 3.6$\sigma$ significance and the step after mass step correction being -0.122 $\pm$ 0.0390 at 3.1$\sigma$. As a point of comparison, the mass step was originally modeled by the Pantheon+ team in our SNe distances with a size of 0.05425, less than half the size of our local step with oxygen abundance. The mass step recently recovered by \citet{ginolin2025a} is 0.145 $\pm$ 0.021 at a significance of 6.8$\sigma$ with a sample size of 945, about the same size as our local metallicity step although with much higher significance. This implies that local oxygen abundance carries important independent information for SNe Ia standardization, and may suggest using metallicity to standardize SNe Ia instead of or in addition to stellar mass could improve the accuracy and potentially precision of SNe Ia distance measurements. 

The local step in oxygen abundance presented here provides a possible way to account for host galaxy environment bias in SNe Ia that may help increase precision and accuracy when measuring SNe Ia distances. However, there is no strong consensus on how to best correct SNe Ia luminosities for the effect of host galaxy environment, with different groups finding different steps even when measuring the same property. The Legacy Survey of Space and Time (LSST) with the Vera C. Rubin telescope and the High-Latitude Time-Domain Survey with the {\it Nancy Grace Roman Space Telescope} will provide both a larger sample size and increased depth, allowing for the assembly of a much larger set of SNe Ia that can be used to examine in detail the dependence of HRs on host galaxy properties. 

\section{Acknowledgements}

We thank Coyne Gibson, Illa Rivero Losada, and David Doss for observing support and the staff at McDonald Observatory and the Harlan J. Smith telescope. We thank Hayley Williams for assistance in writing code for this project. 

A.M.I. and P.L.K are supported by NASA ADAP program 80NSSC21K0992. P.L.K. also acknowledges NSF AAG program AST-2308051. J.C.W. was supported in part by NSF grant 1813825. 

The Pan-STARRS1 Surveys (PS1) and the PS1 public science archive have been made possible through contributions by the Institute for Astronomy, the University of Hawaii, the Pan-STARRS Project Office, the Max-Planck Society and its participating institutes, the Max Planck Institute for Astronomy, Heidelberg and the Max Planck Institute for Extraterrestrial Physics, Garching, The Johns Hopkins University, Durham University, the University of Edinburgh, the Queen's University Belfast, the Harvard-Smithsonian Center for Astrophysics, the Las Cumbres Observatory Global Telescope Network Incorporated, the National Central University of Taiwan, the Space Telescope Science Institute, the National Aeronautics and Space Administration under Grant No. NNX08AR22G issued through the Planetary Science Division of the NASA Science Mission Directorate, the National Science Foundation Grant No. AST-1238877, the University of Maryland, Eotvos Lorand University (ELTE), the Los Alamos National Laboratory, and the Gordon and Betty Moore Foundation. 

The reference images in this paper that are from PS1 and can be accessed via \dataset[https://doi.org/10.17909/s0zg-jx37]{https://doi.org/10.17909/s0zg-jx37}. These images were retrieved from the Mikulski Archive for Space Telescopes (MAST) at the Space Telescope Science Institute. STScI is operated by the Association of Universities for Research in Astronomy, Inc., under NASA contract NAS5–26555. Support to MAST for these data is provided by the NASA Office of Space Science via grant NAG5–7584 and by other grants and contracts.

This work is in part based on observations obtained with the Samuel Oschin Telescope 48-inch and the 60-inch Telescope at the Palomar Observatory as part of the Zwicky Transient Facility project. ZTF is supported by the National Science Foundation under Grant No. AST-2034437 and a collaboration including Caltech, IPAC, the Weizmann Institute for Science, the Oskar Klein Center at Stockholm University, the University of Maryland, Deutsches Elektronen-Synchrotron and Humboldt University, the TANGO Consortium of Taiwan, the University of Wisconsin at Milwaukee, Trinity College Dublin, Lawrence Livermore National Laboratories, and IN2P3, France. Operations are conducted by COO, IPAC, and UW.

Funding for the Sloan Digital Sky Survey IV has been provided by the Alfred P. Sloan Foundation, the U.S. Department of Energy Office of Science, and the Participating Institutions. 

SDSS-IV acknowledges support and resources from the Center for High Performance Computing at the University of Utah. The SDSS website is www.sdss4.org.

SDSS-IV is managed by the Astrophysical Research Consortium for the Participating Institutions of the SDSS Collaboration including the Brazilian Participation Group, the Carnegie Institution for Science, Carnegie Mellon University, Center for Astrophysics | Harvard \& Smithsonian, the Chilean Participation Group, the French Participation Group, Instituto de Astrof\'isica de Canarias, The Johns Hopkins University, Kavli Institute for the Physics and Mathematics of the Universe (IPMU) / University of Tokyo, the Korean Participation Group, Lawrence Berkeley National Laboratory, Leibniz Institut f\"ur Astrophysik Potsdam (AIP),  Max-Planck-Institut f\"ur Astronomie (MPIA Heidelberg), Max-Planck-Institut f\"ur Astrophysik (MPA Garching), Max-Planck-Institut f\"ur Extraterrestrische Physik (MPE), National Astronomical Observatories of China, New Mexico State University, New York University, University of Notre Dame, Observat\'ario Nacional / MCTI, The Ohio State University, Pennsylvania State University, Shanghai Astronomical Observatory, United Kingdom Participation Group, Universidad Nacional Aut\'onoma de M\'exico, University of Arizona, University of Colorado Boulder, University of Oxford, University of Portsmouth, University of Utah, University of Virginia, University of Washington, University of Wisconsin, Vanderbilt University, and Yale University.

Funding for the SDSS and SDSS-II has been provided by the Alfred P. Sloan Foundation, the Participating Institutions, the National Science Foundation, the U.S. Department of Energy, the National Aeronautics and Space Administration, the Japanese Monbukagakusho, the Max Planck Society, and the Higher Education Funding Council for England. The SDSS Web Site is http://www.sdss.org/.

The SDSS is managed by the Astrophysical Research Consortium for the Participating Institutions. The Participating Institutions are the American Museum of Natural History, Astrophysical Institute Potsdam, University of Basel, University of Cambridge, Case Western Reserve University, University of Chicago, Drexel University, Fermilab, the Institute for Advanced Study, the Japan Participation Group, Johns Hopkins University, the Joint Institute for Nuclear Astrophysics, the Kavli Institute for Particle Astrophysics and Cosmology, the Korean Scientist Group, the Chinese Academy of Sciences (LAMOST), Los Alamos National Laboratory, the Max-Planck-Institute for Astronomy (MPIA), the Max-Planck-Institute for Astrophysics (MPA), New Mexico State University, Ohio State University, University of Pittsburgh, University of Portsmouth, Princeton University, the United States Naval Observatory, and the University of Washington.

\bibliography{Metal_Bib}
\bibliographystyle{aasjournal}

\appendix

\section{Sample Data}

This is a selection of the complete data used in this paper. For the complete data, refer to the machine-readable table online. 

\startlongtable
\begin{deluxetable}{lllllllll}
\tabletypesize{\scriptsize}
    \tablehead{
    \colhead{Supernova} & \colhead{RA}    & \colhead{DEC}   & \colhead{z\tablenotemark{a}} & \colhead{Extraction}         & \colhead{HR\tablenotemark{b}}                              & \colhead{HR\tablenotemark{c}} & \colhead{N2} & \colhead{12+log(O/H)\tablenotemark{d}}\\
    \colhead{}          & \colhead{(deg)} & \colhead{(deg)} & \colhead{}                   & \colhead{Radius ($\arcsec$)} & \colhead{} & \colhead{} & \colhead{(Local)} & \colhead{(Local)}
    }
    \centering
    \startdata
        ASASSN-15so & 168.55 & 48.32 & 0.0077 $\pm$ 0.0012& 5.67 $\pm$ 0.856& 0.0295 $\pm$ 0.106& 0.140 $\pm$ 0.268& 0.628 $\pm$ 0.0266& 8.78 $\pm$ 0.0059\\
        SN1981B & 188.62 & 2.20 & 0.0061 $\pm$ 0.0012& 14.0 $\pm$ 2.69& 0.0875 $\pm$ 0.0863& -0.0902 $\pm$ 0.615& 0.530 $\pm$ 0.00350& 8.66 $\pm$ 0.0012\\
        SN1990O & 258.90 & 16.32 & 0.031 $\pm$ 0.0012& 1.62 $\pm$ 0.0612& -0.0750 $\pm$ 0.0721& -0.169 $\pm$ 0.166& 0.842 $\pm$ 0.0740& 8.76 $\pm$ 0.022\\
        SN1994S & 187.84 & 29.13 & 0.016 $\pm$ 0.0012& 3.03 $\pm$ 0.219& -0.100 $\pm$ 0.0649& -0.203 $\pm$ 0.225& 0.714 $\pm$ 0.0214& 8.69 $\pm$ 0.0046\\
        SN1994ae & 161.76 & 17.28 & 0.0054 $\pm$ 0.0012& 7.77 $\pm$ 1.68& 0.155 $\pm$ 0.0749& 0.353 $\pm$ 0.340& 0.449 $\pm$ 0.0209& 8.62 $\pm$ 0.0065\\
        SN1995ac & 341.39 & -8.75 & 0.049 $\pm$ 0.0012& 1.05 $\pm$ 0.0252& -0.250 $\pm$ 0.0603& -0.344 $\pm$ 0.136& 0.769 $\pm$ 0.0389& 8.68 $\pm$ 0.012\\
        SN1995al & 147.73 & 33.55 & 0.0059 $\pm$ 0.0012& 6.63 $\pm$ 1.31& -0.0505 $\pm$ 0.168& 0.329 $\pm$  0.359& 0.552 $\pm$ 0.0183& 8.79 $\pm$ 0.0046\\
        SN1996C & 207.70 & 49.32 & 0.029 $\pm$ 0.0012& 1.73 $\pm$ 0.0704& 0.159 $\pm$ 0.0676& 0.0159 $\pm$ 0.251& 0.415 $\pm$ 0.0493& 8.61 $\pm$ 0.017\\
        SN1996bl & 9.07 & 11.39 & 0.035 $\pm$ 0.0012& 1.44 $\pm$ 0.0485& -0.118 $\pm$ 0.0618& -0.190 $\pm$ 0.156& 0.555 $\pm$ 0.0418& 8.79 $\pm$ 0.012\\
        SN1996bv & 94.05 & 57.05 & 0.017 $\pm$ 0.0012& 2.94 $\pm$ 0.205& -0.2028 $\pm$ 0.0619& -0.228 $\pm$ 0.298& 0.415 $\pm$ 0.0322& 8.60 $\pm$ 0.011\\
        SN1997bp & 191.72 & -11.64 & 0.0081 $\pm$ 0.0012& 6.23 $\pm$ 0.908& 0.0177 $\pm$ 0.214& -0.599 $\pm$ 0.425& 0.585 $\pm$ 0.0423& 8.75 $\pm$ 0.010\\
        SN1997bq & 154.27 & 73.38 & 0.010 $\pm$ 0.0012& 5.15 $\pm$ 0.605& 0.0981 $\pm$ 0.175& -0.092 $\pm$ 0.324& 0.601 $\pm$ 0.0372& 8.66 $\pm$ 0.011\\
        SN1997do & 111.68 & 47.09 & 0.010 $\pm$ 0.0012& 4.65 $\pm$ 0.518& -0.000130 $\pm$ 0.0607& -0.170 $\pm$ 0.365& 0.349 $\pm$ 0.0247& 8.59 $\pm$ 0.010\\
        SN1998V & 275.66 & 15.70 & 0.017 $\pm$ 0.0012& 2.86 $\pm$ 0.194& -0.154 $\pm$ 0.0789& -0.216 $\pm$ 0.231& 0.593 $\pm$ 0.0625& 8.74 $\pm$ 0.015\\
        SN1998ab & 192.20 & 41.92 & 0.028 $\pm$ 0.0012& 1.78 $\pm$ 0.0738& -0.458 $\pm$ 0.0576& -0.497 $\pm$ 0.228& 0.594 $\pm$ 0.0460& 8.78 $\pm$ 0.012\\
        SN1998aq & 179.11 & 55.13 & 0.0037 $\pm$ 0.0012& 9.33 $\pm$ 2.95& -0.109 $\pm$ 0.0893& 0.497 $\pm$ 0.545& 0.502 $\pm$ 0.0241& 8.73 $\pm$ 0.0067\\
        SN1998dh & 348.67 & 4.54 & 0.0077 $\pm$ 0.0012& 6.52 $\pm$ 0.990& 0.163 $\pm$ 0.135& 0.0140 $\pm$ 0.317& 0.492 $\pm$ 0.0305& 8.60 $\pm$ 0.0086\\
        SN1998es & 24.32 & 5.88 & 0.010 $\pm$ 0.0012& 5.09 $\pm$ 0.626& -0.119 $\pm$ 0.0543& -0.163 $\pm$ 0.373& 0.521 $\pm$ 0.0321& 8.71 $\pm$ 0.0086\\
        SN1999aa & 126.93 & 21.49 & 0.016 $\pm$ 0.0012& 3.11 $\pm$ 0.230& 0.0581 $\pm$ 0.0540& -0.0445 $\pm$ 0.209& 0.569 $\pm$ 0.0435& 8.77 $\pm$ 0.013\\
        SN1999cc & 240.68 & 37.36 & 0.031 $\pm$ 0.0012& 1.60 $\pm$ 0.0595& -0.0209 $\pm$ 0.0576& -0.102 $\pm$ 0.169& 0.614 $\pm$ 0.0324& 8.78 $\pm$ 0.0079\\
        SN1999cp & 211.63 & -5.45 & 0.010 $\pm$ 0.0012& 4.91 $\pm$ 0.595& 0.202 $\pm$ 0.0926& 0.0425 $\pm$ 0.254& 0.287 $\pm$ 0.0293& 8.52 $\pm$ 0.014\\
        SN1999dg & 227.87 & 13.48 & 0.023 $\pm$ 0.0012& 2.19 $\pm$ 0.114& 0.0173 $\pm$ 0.116& -0.111 $\pm$ 0.246& 2.263 $\pm$ 0.313&  * \\
        SN1999dk & 22.86 & 14.28 & 0.014 $\pm$ 0.0012& 3.50 $\pm$ 0.292& 0.0323 $\pm$ 0.0568& -0.248 $\pm$ 0.296& 0.439 $\pm$ 0.0515& 8.70 $\pm$ 0.018\\
        SN1999dq & 38.50 & 20.98 & 0.013 $\pm$ 0.0012& 3.74 $\pm$ 0.327& -0.177 $\pm$ 0.160& -0.335 $\pm$ 0.262& 0.565 $\pm$ 0.0224& 8.80 $\pm$ 0.0058\\
        SN1999gp & 37.91 & 39.38 & 0.026 $\pm$ 0.0012& 1.91 $\pm$ 0.0856& 0.0478 $\pm$ 0.0555& 0.0102 $\pm$ 0.206& 0.544 $\pm$ 0.0373& 8.66 $\pm$ 0.010\\
        SN2000cf & 238.23 & 65.94 & 0.036 $\pm$ 0.0012& 1.38 $\pm$ 0.0443& 0.146 $\pm$ 0.0592& 0.0199 $\pm$ 0.166& 0.403 $\pm$ 0.0284& 8.59 $\pm$ 0.010\\
        SN2000cw & 356.85 & 28.39 & 0.029 $\pm$ 0.0012& 1.72 $\pm$ 0.0694& 0.218 $\pm$ 0.106& 0.0925 $\pm$ 0.224& 0.529 $\pm$ 0.0267& 8.66 $\pm$ 0.0087\\
        SN2000dg & 1.56 & 8.89 & 0.037 $\pm$ 0.0012& 1.35 $\pm$ 0.0424& 0.137 $\pm$ 0.172& -0.00057 $\pm$ 0.289& 0.747 $\pm$ 0.0622& 8.73 $\pm$ 0.015\\
        SN2000dk & 16.85 & 32.41 & 0.016 $\pm$ 0.0012& 2.98 $\pm$ 0.212& -0.0553 $\pm$ 0.0613& -0.120 $\pm$ 0.257& 2.412 $\pm$ 0.245&  * \\
        SN2000dn & 346.27 & -3.20 & 0.033 $\pm$ 0.0012& 1.53 $\pm$ 0.0554& 0.0459 $\pm$ 0.110& 0.0541 $\pm$ 0.221& 0.368 $\pm$ 0.0633& 8.50 $\pm$ 0.032\\
        SN2001az & 248.62 & 76.03 & 0.041 $\pm$ 0.0012& 1.25 $\pm$ 0.0359& 0.147 $\pm$ 0.0721& 0.0482 $\pm$ 0.151& 0.574 $\pm$ 0.0244& 8.68 $\pm$ 0.0087\\
        SN2001bg & 128.83 & 28.47 & 0.0072 $\pm$ 0.0012& 6.19 $\pm$ 1.01& 0.121 $\pm$ 0.180& 0.0163 $\pm$ 0.359& 0.673 $\pm$ 0.0328& 8.77 $\pm$ 0.0069\\
        SN2001ck & 219.46 & 30.48 & 0.035 $\pm$ 0.0012& 1.42 $\pm$ 0.0489& 0.0215 $\pm$ 0.115& -0.106 $\pm$ 0.223& 0.815 $\pm$ 0.0425& 8.73 $\pm$ 0.0081\\
        SN2001da & 358.39 & 8.12 & 0.017 $\pm$ 0.0012& 2.96 $\pm$ 0.209& -0.0411 $\pm$ 0.140& -0.0839 $\pm$ 0.325& 0.784 $\pm$ 0.0235& 8.74 $\pm$ 0.0072\\
        SN2001dl & 320.26 & 9.18 & 0.021 $\pm$ 0.0012& 2.30 $\pm$ 0.125& 0.483 $\pm$ 0.0768& 0.448 $\pm$ 0.376& 0.431 $\pm$ 0.0255& 8.64 $\pm$ 0.0083\\
        SN2001en & 21.35 & 34.03 & 0.015 $\pm$ 0.0012& 3.20 $\pm$ 0.243& -0.0999 $\pm$ 0.0596& -0.228 $\pm$ 0.314& 0.535 $\pm$ 0.0191& 8.62 $\pm$ 0.0051\\
        SN2001fe & 144.49 & 25.49 & 0.014 $\pm$ 0.0012& 3.39 $\pm$ 0.273& 0.0219 $\pm$ 0.0582& -0.0950 $\pm$ 0.241& 0.603 $\pm$ 0.0257& 8.77 $\pm$ 0.0062\\
        \enddata
    \tablenotetext{a}{Includes additional uncertainty corresponding to 350 km/s peculiar velocity}
    \tablenotetext{b}{Brout, personal communication}
    \tablenotetext{c}{\citet{brout2022}}
    \tablenotetext{d}{An asterisk in this column indicates that the galaxy did not have a signal-to-noise ratio higher than 2 in the four lines required to measure O3N2.}
    \label{tab:dataprev}
\end{deluxetable}

\section{No Light Curve Cut Analysis}
\label{app:LC}

In addition to the main result presented in Section \ref{sec:results}, we also performed an analysis including SNe Ia that do not pass light curve cuts. 
The primary results of this analysis are presented here in Tables \ref{tab:logOH_LC} and \ref{tab:N2_LC}, with additional results in Tables \ref{tab:logOH_LC_pan}, \ref{tab:N2_LC_pan}, and \ref{tab:N2_LC_extra}. This analysis includes Cepheid host galaxies. We find a step of -0.153 $\pm$ 0.0378 at 4.0$\sigma$ when using 12+log(O/H) derived from O3N2, and a step of -0.0762 $\pm$ 0.0445 at 1.7$\sigma$ when using N2. When using the N2 diagnostic with the O3N2 SNR criteria, we find a step of -0.107 $\pm$ 0.0412 at 2.6$\sigma$. As with the main analysis, we find that the step in N2 is larger when using the O3N2 SNR criteria. In line with the main analysis, we also find that the impact of mass step correction is minimal. We also find that the global step is smaller and less significant than the local one when using O3N2, while the opposite is true when using N2, again as in our main analysis.

\begin{table*}[h!tbp]
    \centering
    \begin{tabular}{|c|c|c|c|c|}
        \hline
        Step Location & Region & Sample Size & Step Size (mag) & Significance \\
        \hline
        8.70 & Local  & 80 & -0.153 $\pm$ 0.0378 & 4.0$\sigma$ \\
        8.71 & Global & 80 & -0.110 $\pm$ 0.0461 & 2.4$\sigma$ \\
        \hline
    \end{tabular}
    \caption{Step location, sample size, step size, and significance in 12+log(O/H) as derived from O3N2. ``Local" refers to the oxygen abundance measured with a 5 kpc radius of the supernova location; ``global" refers to the oxygen abundance measured from the integrated spectrum of the galaxy. These results use} the HRs with no mass step correction.
    \label{tab:logOH_LC}
\end{table*} 

\begin{table*}[h!tbp]
    \centering
    \begin{tabular}{|c|c|c|c|c|}
        \hline
        Step Location & Region & Sample Size & Step Size (mag) & Significance \\
        \hline
        8.71 & Local  & 80 & -0.133  $\pm$ 0.0386 & 3.4$\sigma$ \\
        \hline
    \end{tabular}
    \caption{As Table \ref{tab:logOH_LC}, but using HRs with mass step correction applied, giving step location, sample size, step size, and significance. ``Local" refers to the oxygen abundance measured with a 5 kpc radius of the supernova location.}
    \label{tab:logOH_LC_pan}
\end{table*} 

\begin{table*}[h!tbp]
    \centering
    \begin{tabular}{|c|c|c|c|c|}
        \hline
        Step Location & Region & Sample Size & Step Size (mag) & Significance \\
        \hline
        8.74 & Local  & 88 & -0.0762 $\pm$ 0.0445 & 1.7$\sigma$ \\
        8.74 & Global & 88 & -0.139  $\pm$ 0.0427 & 3.3$\sigma$ \\
        \hline
    \end{tabular}
    \caption{As Table \ref{tab:logOH_LC}, but using N2 instead of O3N2 to measure oxygen abundance, giving step location, sample size, step size, and significance. ``Local" refers to the oxygen abundance measured with a 5 kpc radius of the supernova location; ``global" refers to the oxygen abundance measured from the integrated spectrum of the galaxy. These results use} the HRs with no mass step correction.
    \label{tab:N2_LC}
\end{table*} 

\begin{table*}[h!tbp]
    \centering
    \begin{tabular}{|c|c|c|c|c|}
        \hline
        Step Location & Region & Sample Size & Step Size (mag) & Significance \\
        \hline
        8.74 & Local  & 80  & -0.107 $\pm$ 0.0412 & 2.6$\sigma$ \\
        \hline
    \end{tabular}
    \caption{As Table \ref{tab:N2_LC}, but using the SNR criteria for O3N2 instead of a simple H$\alpha$ cut, giving step location, sample size, step size, and significance. ``Local" refers to the oxygen abundance measured with a 5 kpc radius of the supernova location. These results use} the HRs with no mass step correction.
    \label{tab:N2_LC_extra}
\end{table*} 

\begin{table*}[h!tbp]
    \centering
    \begin{tabular}{|c|c|c|c|c|}
        \hline
        Step Location & Cuts & Sample Size & Step Size (mag) & Significance \\
        \hline
        8.74 & Local  & 88  & -0.103 $\pm$ 0.0440 & 2.3$\sigma$ \\
        \hline
    \end{tabular}
    \caption{As Table \ref{tab:N2_LC}, but using HRs with mass step correction applied, giving step location, sample size, step size, and significance. ``Local" refers to the oxygen abundance measured with a 5 kpc radius of the supernova location. }
    \label{tab:N2_LC_pan}
\end{table*} 

We find that in comparison to the main result, $-0.136 \pm 0.0378$, applying light curve cuts slightly raises the size and significance of the step.

\section{Cepheid Host Analysis}
\label{app:ceph}

In addition to the main sample presented in Section \ref{sec:results}, we also performed an analysis of a subsample that excludes Cepheid hosts. 
The selection of SNe in Cepheid host galaxies differs from that of SNe in the Hubble flow, although recent SH0ES analyses assemble samples whose morphologies are congruent. \citet{wojtak2024} have also found that the value of $R_V$ may not be the same in Cepheid host galaxies as in the host galaxies of Hubble-flow SNe.

The results are presented here, with the primary results in Tables \ref{tab:logOH_ceph} and \ref{tab:N2_ceph} and additional results in Tables \ref{tab:logOH_ceph_pan}, \ref{tab:N2_ceph_extra}, and \ref{tab:N2_ceph_pan}. Using the same criteria for the main analysis, that is, applying light curve cuts, we find a step of $-0.121 \pm 0.490$ at 2.5$\sigma$ significance when using 12+log(O/H) derived from O3N2, and a step of $-0.0389 \pm 0.0500$ at 0.78$\sigma$ when using N2. When using the O3N2 SNR criteria, we find a step in N2 of $-0.0439 \pm 0.0590$ at 0.86$\sigma$. As with the main analysis, we find that the step in N2 is larger when using the O3N2 SNR criteria. We also find that the trends comparing global and local steps hold when excluding Cepheid hosts. When using O3N2, the global step is smaller and less significant than the local one; when using N2, on the other hand, the global step is larger and more significant than the local one. We also find a minimal impact when applying mass step correction. However, the statistical significances of the differences are modest.

\begin{table*}[h!tbp]
    \centering
    \begin{tabular}{|c|c|c|c|c|}
        \hline
        Step Location & Region & Sample Size & Step Size (mag) & Significance \\
        \hline
        8.71 & Local  & 52 & -0.121  $\pm$ 0.0490 & 2.5$\sigma$ \\
        8.71 & Global & 52 & -0.0250 $\pm$ 0.0566 & 0.44$\sigma$ \\
        \hline
    \end{tabular}
    \caption{Step location, sample size, step size, and significance in 12+log(O/H) as derived from O3N2. ``Local" refers to the oxygen abundance measured with a 5 kpc radius of the supernova location; ``global" refers to the oxygen abundance measured from the integrated spectrum of the galaxy. These results use} the HRs with no mass step correction.
    \label{tab:logOH_ceph}
\end{table*} 

\begin{table*}[h!tbp]
    \centering
    \begin{tabular}{|c|c|c|c|c|}
        \hline
        Step Location & Region & Sample Size & Step Size (mag) & Significance \\
        \hline
        8.71 & Local & 52 & -0.0966 $\pm$ 0.0518 & 1.9$\sigma$ \\
        \hline
    \end{tabular}
    \caption{As Table \ref{tab:logOH_ceph}, but using HRs with mass step correction applied, giving step location, sample size, step size, and significance. ``Local" refers to the oxygen abundance measured with a 5 kpc radius of the supernova location.}
    \label{tab:logOH_ceph_pan}
\end{table*} 

\begin{table*}[h!tbp]
    \centering
    \begin{tabular}{|c|c|c|c|c|}
        \hline
        Step Location & Region & Sample Size & Step Size (mag) & Significance \\
        \hline
        8.75 & Local  & 58 & -0.0389 $\pm$ 0.0500 & 0.78$\sigma$ \\
        8.74 & Global & 58 & -0.0622 $\pm$ 0.0516 & 1.2$\sigma$ \\
        \hline
    \end{tabular}
    \caption{As Table \ref{tab:logOH_ceph}, but using N2 instead of O3N2 to measure oxygen abundance, giving step location, sample size, step size, and significance. ``Local" refers to the oxygen abundance measured with a 5 kpc radius of the supernova location; ``global" refers to the oxygen abundance measured from the integrated spectrum of the galaxy. These results use} the HRs with no mass step correction.
    \label{tab:N2_ceph}
\end{table*} 

\begin{table*}[h!tbp]
    \centering
    \begin{tabular}{|c|c|c|c|c|}
        \hline
        Step Location & Region & Sample Size & Step Size (mag) & Significance \\
        \hline
        8.75 & Local & 52 & -0.0439 $\pm$ 0.0509 & 0.86$\sigma$ \\
        \hline
    \end{tabular}
    \caption{As Table \ref{tab:N2_ceph}, but using the SNR criteria for O3N2 instead of a simple H$\alpha$ cut, giving step location, sample size, step size, and significance. ``Local" refers to the oxygen abundance measured with a 5 kpc radius of the supernova location. These results use} the HRs with no mass step correction.
    \label{tab:N2_ceph_extra}
\end{table*} 

\begin{table*}[h!tbp]
    \centering
    \begin{tabular}{|c|c|c|c|c|}
        \hline
        Step Location & Cuts & Sample Size & Step Size (mag) & Significance \\
        \hline
        0.54 & Local & 58 & -0.0697 $\pm$ 0.0552 & 1.3$\sigma$ \\
        \hline
    \end{tabular}
    \caption{As Table \ref{tab:N2_ceph}, but using HRs with mass step correction applied, giving step location, sample size, step size, and significance. ``Local" refers to the oxygen abundance measured with a 5 kpc radius of the supernova location. }
    \label{tab:N2_ceph_pan}
\end{table*} 

We find that in comparison to the main result, excluding Cepheid hosts modestly reduces the size and significance of the step: -0.136 $\pm$ 0.0378 at 3.6$\sigma$ including Cepheid hosts, and $-0.121 \pm 0.490$ at 2.5$\sigma$ excluding them.

\section{Comparison With Other Results}
\label{app:compare}

To compare our results with those in the literature, we identified papers that constrain a step in HRs with oxygen abundance. All the steps in the papers we found use a global oxygen abundance measurement. These published constraints are listed in Table \ref{tab:compare}, along with comparison with our results. While the samples likely have some overlap, \citet{childress2013a} uses a Nearby Supernova Factory sample, \citet{pan2014} uses a sample of Palomar Transit Facility SNE, and \citet{galbany2022} uses SNe collected by the Sloan Digital Sky Survey-II Supernova Survey. \citet{childress2013a} uses a mix of the N2 diagnostic and the R$_{23}$ diagnostic, $\log(([\text{O II}] \lambda 3727 + [\text{O III}] \lambda 5007,4958)/H\beta)$, from \citet{kobulnicky2004}. \citet{pan2014} use a combination of the N2 diagnostic, the R$_{23}$ diagnostic with a calibration described in \citet{kewley2002}, and the $[\text{N II}]\lambda6584/[\text{O II}] ]\lambda 3727$ ratio. \citet{galbany2022} used the O3N2 diagnostic to measure 12+log(O/H). 

We note that the location of the step is not described by \citet{galbany2022}, so we estimate the step location using Figure 9 from that paper. 

When calculating tensions, we use the main sample results, -0.136 $\pm$ 0.0378 for the local step and -0.0794 $\pm$ 0.0439 for the global step. 

\begin{table*}[h]
    \centering
    \begin{tabular}{|c|c|c|c|c|c|c|c|}
    \hline
         Citation & Sample size & Source & Step size (mag) & Significance & Split & Global tension & Local tension \\ \hline
         This paper, local             & 81  &    -        & -0.136  $\pm$ 0.0378 & 3.6$\sigma$  & 8.71 & -            & 0.98$\sigma$ \\
         This paper, global            & 81  &    -        & -0.0794 $\pm$ 0.0439 & 1.8$\sigma$  & 8.71 & 0.98$\sigma$ & - \\
         \hline
         \citet{childress2013a}        & 69  & SNFactory   & -0.103  $\pm$ 0.036  & 2.9$\sigma$  & 8.8  & 0.42$\sigma$ & 0.63$\sigma$ \\
         \citet{pan2014},              & 36  & PTF         & -0.115  $\pm$ 0.046  & 2.5$\sigma$  & 8.65 & 0.56$\sigma$ & 0.35$\sigma$ \\
         \citet{galbany2022},          & 589 & SDSS-II SN  & -0.033  $\pm$ 0.022  & 1.49$\sigma$ & 8.65 & 0.94$\sigma$  & 2.4$\sigma$ \\
         aperture corrected            &     &             &                      &              &  &                  &  \\
         \citet{galbany2022},          & 475 & SDSS-II SN  & -0.051  $\pm$ 0.026  & 1.96$\sigma$ & 8.65 & 0.56$\sigma$ & 1.9$\sigma$ \\
         \textit{g}-fraction corrected &     &             &                      &              &  &                  &  \\
         \hline
    \end{tabular}
    \caption{Comparison between our results with results from other papers and samples. ``Global tension'' refers to the tension between the result in the cited paper and our global measurement. ``Local tension" refers to the tension between the result in the cited paper and our local measurement. ``SNFactory'' is the Nearby Supernova Factory, ``PTF'' is the Palomar Transient Facility, and ``SDSS-II SN'' is the Sloan Digital Sky Survey-II Supernova Survey}
    \label{tab:compare}
\end{table*}

We find that in general, our global results are in less than 2$\sigma$ tension with comparable samples. However, our local result is in stronger tension, even above 2$\sigma$ when compared with \citet{galbany2022}.




\end{document}